\documentclass[reprint,superscriptaddress,amsmath,amssymb,
aps,prl,floatfix,nofootinbib,nobibnotes]{revtex4-2}
\usepackage{graphicx}
\usepackage{bm}
\usepackage{hyperref}
\usepackage{booktabs}
\hypersetup{colorlinks=true,citecolor=blue,linkcolor=blue,urlcolor=blue}

\newcommand{\Rc}{R_{\mathrm{cusp}}}
\newcommand{\Rhat}{R_{\mathrm{cusp}}^{\mathrm{signed}}}
\newcommand{\Msun}{M_\odot}

\begin{document}

\title{Extreme Cusp Lensing Anomalies as Probes of Dense Dark Matter Subhalos}

\author{Shucheng Xiang}
\author{Daneng Yang}
\email{yangdn@pmo.ac.cn}
\author{Siyuan Hou}
\author{Lei Lei}
\author{Guoliang Li}
\author{Yi-Zhong Fan}
\affiliation{Purple Mountain Observatory, Chinese Academy of Sciences, Nanjing 210023, Jiangsu, China}
\affiliation{School of Astronomy and Space Sciences, University of Science and Technology of China, Hefei 230026, Anhui, China}
\date{\today}

\begin{abstract}
Flux-ratio anomalies in strongly lensed quasars probe compact dark matter substructure. In cusp configurations, three highly magnified images approximately satisfy a signed-magnification cancellation, making their flux imbalance sensitive to localized perturbations. Using W2M J1042+1641, with its extreme cusp anomaly measured in JWST warm-dust emission, we show that a single dense subhalo added to the smooth macrolens can reproduce the observed imbalance. We quantify the required subhalo masses, alignments, and occurrence probabilities through forward ray tracing and rare-event sampling, comparing cold dark matter (CDM) with one- and two-component self-interacting dark matter (SIDM) for $10^8$--$10^{10}\Msun$ subhalos at specified gravothermal phases. Our results reveal how gravothermal collapse and mass segregation enlarge the viable alignment area while preserving the observed image positions. The occurrence probability can be $10^4$ times higher than in CDM for deeply core-collapsed subhalos, which increases to $10^6$ if the flux ratio is further constrained. Extreme cusp lenses can therefore probe the masses at which dark matter halos undergo gravothermal collapse and reveal a population of massive, compact subhalos. 
\end{abstract}

\maketitle

\emph{Introduction.} Strong gravitational lensing provides a valuable probe of dark matter substructure, including subhalos with little or no starlight. Gravitational imaging of arcs and Einstein rings has revealed dark perturbers~\cite{Vegetti:2008eg,Vegetti:2012mc,Minor:2020hic,Nadler:2023nrd,Vegetti:2023mgp,Yu:2025tmp,Enzi:2024ygw,Zhang:2026gur,Li:2025kpb,He:2025wco,Tekverk:2026slk,Kong:2025sqx}, some with concentrations and density profiles that challenge standard cold dark matter (CDM) predictions~\cite{Minor:2020hic}. Galaxy-galaxy strong lensing by cluster substructure shows a persistent excess over CDM predictions~\cite{Meneghetti:2020yif,Meneghetti:2023fug,Robertson:2021ggsl,Bahe:2021bcs,Granata:2023ryu,Tokayer:2024wwo,Roche:2026jan}, favoring self-interacting dark matter (SIDM), whose gravothermal contraction can be enhanced by compact stellar components~\cite{Yang:2026vpq}. Quasar flux ratios also probe low-mass substructure through changes in image magnifications~\cite{Mao:1997ek,Metcalf:2001ap,Dalal:2001fq,Xu:2014dda,Hsueh:2019ynk}. In particular, cusp configurations provide a sensitive test through an approximate balance among image magnifications~\cite{Keeton:2002qt}, with sensitivity extending to compact subhalos of $\sim10^6\Msun$~\cite{Gilman:2021sdr,Gilman:2022ida}. 

In SIDM, gravothermal core collapse and mass segregation in multi-component models provide natural mechanisms for producing denser substructures than in CDM, offering testable strong-lensing signatures~\cite{Gilman:2021sdr,Yang:2021kdf,Nadler:2023nrd,Yang:2025dgl,Patil:2025nmj,Yang:2025xsp}. The population of core-collapsed halos depends on halo mass, concentration, environment, and the presence of baryons~\cite{Sameie:2018chj,Despali:2019sidm,Jiang:2022aqw,Rose:2022sidm,Yang:2023jwn,Zhong:2023yzk,Yang:2024tba,Yang:2026vpq,Zeng:2026umo,Mezghanni:2026vnn,Zeng:2021ldo}, offering opportunities to address observational challenges across scales~\cite{Nadler:2023nrd,Yang:2023jwn,Yang:2025xsp,Robertson:2018anx,Harvey:2025paa,Ragagnin:2024deh,Lee:2026otu}. A recent JWST flux-ratio analysis of 29 quadruply imaged quasars found a preference for core-collapsed SIDM halos~\cite{Gilman:2026wul}.

The extreme cusp anomaly of W2M J104222.1+164115 (J1042) serves as a benchmark for testing these dense-subhalo scenarios. This system has source and lens redshifts of $z_s=2.517$ and $z_l=0.599$, and the anomaly persists across HST, VLA, and JWST observations~\cite{Glikman_2023,Nierenberg:2023tvi,Keeley:2024brx}. The signed cusp statistic, $R_{\rm cusp}^{\rm signed}$, derived from image fluxes, ranges from approximately $-0.84$ in HST near-infrared imaging to $-0.37$ in ALMA submillimeter emission~\cite{Glikman_2023}.
We adopt the JWST warm-dust value of $-0.554\pm0.032$~\cite{Keeley:2025oig}, where the extended source suppresses stellar microlensing~\cite{Nierenberg:2023tvi}. For comparison, the reference smooth-lens model yields $-0.164$. This discrepancy indicates a substantial differential perturbation of the cusp-image magnifications.

Gilman et al.~\cite{Gilman:2026wul} find that massive collapsed perturbers can reproduce J1042 and B2045+265. For J1042, they include an $8\times10^8\Msun$ collapsed line-of-sight halo near A, a $3\times10^6\Msun$ collapsed halo, and additional perturbations. For B2045, they use a $5\times10^9\Msun$ foreground halo near B along with other small perturbers. These benchmarks motivate identifying the halo mass range in which collapse can make extreme cusp anomalies probable.

In this Letter, we show how the J1042 flux imbalance and image configurations simultaneously constrain the mass, concentration, alignment, and configuration of dark matter subhalos. We quantify how gravothermal contraction and mass segregation enlarge the viable alignment area and enhance the anomaly probability, making extreme cusp lenses a sensitive probe of core-collapsed subhalos.

\begin{figure}[ht]
 \includegraphics[width=\columnwidth]{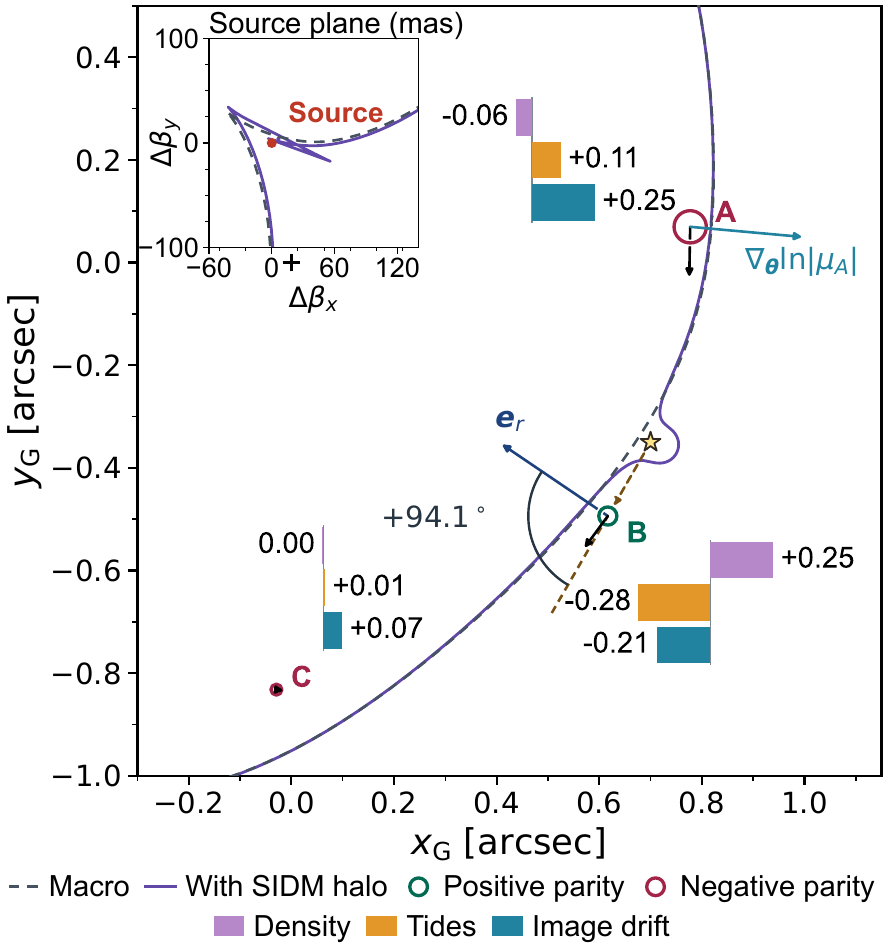}
 \caption{A case of the J1042 cusp triplet after adding a core-collapsing SIDM subhalo (star, $M_{200}=1\times10^9\,\Msun$, $\tau=0.9$). Black arrows show the image shifts from the full lens equation, and the cyan arrow at A points along $\nabla_{\boldsymbol{\theta}}\ln|\mu_{A,0}|$. At B, $\phi_B$ is measured counterclockwise from the inward radial eigenvector $\boldsymbol{e}_r$ to the subhalo-to-B direction. The bars show the first-order density (purple), tidal (orange), and image-drift (blue) terms in $\delta\ln|\mu|$. The inset shows the macro-model (dashed) and perturbed (solid) caustics and the source (red dot).}
 \label{fig:case}
\end{figure}

\emph{Subhalo structure and cusp response.}
In a cusp configuration, three nearby images form a triplet, labeled A, B, and C in Fig.~\ref{fig:case}, with B between the two outer images. The opening angle $\Phi$, measured between the directions from the lens center to A and C, characterizes its narrowness. In the $\Phi\to0$ limit, the flux of B approaches the combined flux of A and C. Departures from this balance can be measured by the signed cusp statistic $\Rhat=(\mu_A+\mu_B+\mu_C)/(|\mu_A|+|\mu_B|+|\mu_C|)$, where $\mu_i$ is the signed magnification and $\Rc=|\Rhat|$. J1042 forms a minor-axis cusp with $\Phi\approx99^\circ$ and image parities $(-,+,-)$. Its observed image fluxes $F_A$, $F_B$, and $F_C$ therefore give $\Rhat=(F_B-F_A-F_C)/(F_A+F_B+F_C)$. The observed $\Rhat=-0.554$ lies $0.390$ below the reference macrolens prediction, requiring $(F_A+F_C)/F_B$ to increase from $1.39$ to $3.48$. This significant flux-ratio imbalance suggests a strong perturbation in the lens model, potentially induced by a subhalo. Here, we explore what kind of subhalos can explain the anomaly.

We compare how CDM and SIDM subhalos affect the flux and positions of the triplet images. We model CDM halos using the Navarro--Frenk--White (NFW) profile, characterized by scale density and radius parameters $(\rho_{s,0},r_{s,0})$. These parameters can be converted into halo mass $M_{200}$ and concentration $c_{200}$, adopting the convention of Ref.~\cite{Dutton:2014xda}. SIDM halos are mapped from the CDM ones using the parametric model of Ref.~\cite{Yang:2023jwn}, with the single-component calibration following Ref.~\cite{Hou:2025gmv} and the two-component calibration following Ref.~\cite{Yang:2025xsp}. Both calibrations use the parametric SIDM (PSIDM) profile~\cite{Hou:2025gmv}
\begin{equation}
\rho_{\rm PSIDM}(r,\tau)=
\frac{\rho_s}
{\left[\left(\frac{r}{r_s}\right)^4+\left(\frac{r_c}{r_s}\right)^4\right]^{\frac{\gamma}{4}}
 \left[1+\left(\frac{r}{r_s}\right)^\beta\right]^{\frac{3-\gamma}{\beta}}},
\label{eq:psidm}
\end{equation}
where $\rho_s$, $r_s$, $r_c$, $\beta$, and $\gamma$ are functions of the gravothermal phase $\tau\equiv t/t_c\in(0,1.08]$, calibrated against simulations in the respective references. Here $t$ is the elapsed evolution time and $t_c$ is the characteristic core-collapse timescale~\cite{Balberg:2002ue,Pollack:2014rja,Essig:2018pzq}. The two-component model SIDM2c assumes two dark matter species with equal number densities and a particle mass ratio $m_H/m_L=3$, incorporating the effect of mass segregation. The phase reached by a halo depends on the SIDM model and its evolution history. Gravothermal evolution proceeds from core formation to core contraction, with the transition occurring at $\tau\approx0.18$ in the adopted calibration. We choose fixed phases $\tau$ to be at least 0.6 to explore halos well into the core-collapse stage, leaving the distribution of phases to dedicated model parameter space studies.

To isolate how subhalo structure affects the flux anomaly in one host system, we fix the macrolens and source, following the lens model in Ref.~\cite{Glikman_2023}, which includes a singular isothermal ellipsoid, external shear, and a nearby galaxy. While allowing macrolens parameters to vary could improve the quality of a single fit, our purpose here is to compare SIDM and CDM signatures in a common reference macrolens. Actually, image configurations and flux ratios probe different aspects of the lens model. The measured lens and source redshifts, effective Einstein radius, and triplet configuration define the macro lens-source model. In contrast, flux ratios and relative position drifts are sensitive to localized changes in the deflection gradient from dense subhalos. For J1042, the well-measured geometry strongly constrains the host macro-lens model, and the anomalous $R_{\rm cusp}$ remains robust even when higher multipoles are included~\cite{Hou:2026tsl}. 

\begin{figure*}[t]
 \includegraphics[width=1\textwidth]{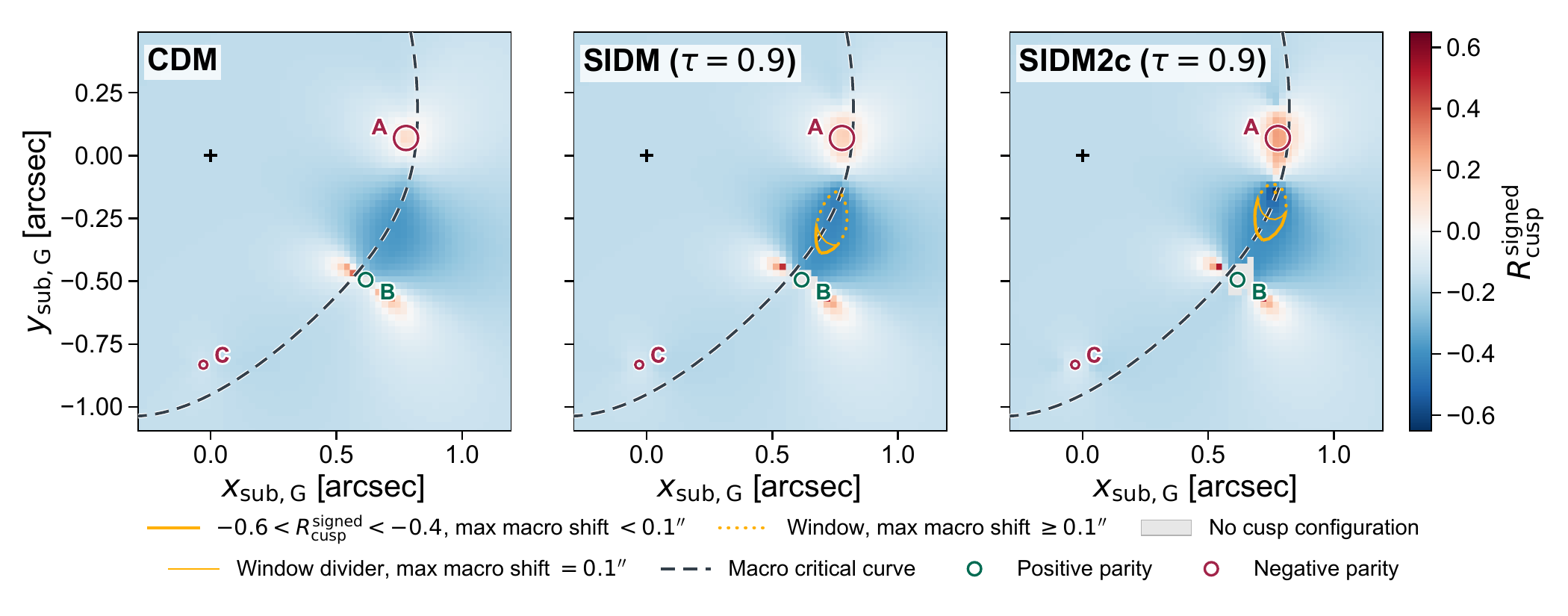}
 \caption{Effect of a single subhalo on the J1042 $\Rhat$ in CDM (left), SIDM (middle), and SIDM2c (right). The test subhalo has mass $10^9\Msun$, pre-infall concentration $c_{200}=17$~\cite{Dutton:2014xda}, and is placed at each map position in the same fixed macrolens and source configuration. The SIDM and SIDM2c subhalos are mapped from the CDM one considering $\tau=0.9$. Colored heat maps show the resulting $\Rhat$.  
 Only in SIDM and SIDM2c are there regions of subhalo alignments that produce $\Rhat$ in the J1042-like window $-0.6<\Rhat<-0.4$, as enclosed by orange curves. Requiring the position drifts of each image to be less than $0.1''$ further narrows the working parameter region to the one enclosed by solid curves. 
 Circles mark reference images with areas proportional to observed flux. The gray dashed curve is the critical curve, and the cross is the lens center. The region shaded in lighter gray corresponds to cases with extra multiple images. }
 \label{fig:maps}
\end{figure*}

Under this controlled setup, we quantify the influence of a subhalo on the flux of individual images through a fractional response $f_i\equiv\delta F_i/F_{i,0}$, where $F_{i,0}$ is the smooth-lens flux. For a circular subhalo and a fixed source,
\begin{equation}
\begin{aligned}
f_i\simeq{}&\underbrace{(\lambda_{t,i}^{-1}+\lambda_{r,i}^{-1})\kappa_{{\rm s},i}}_{\text{density}}\\
&+\underbrace{(\lambda_{t,i}^{-1}-\lambda_{r,i}^{-1})\gamma_{{\rm s},i}\cos2\phi_i}_{\text{tides}}
+\underbrace{\delta\bm\theta_i\cdot\nabla\ln|\mu_{0,i}|}_{\text{drift}}.
\end{aligned}
\label{eq:response}
\end{equation}
where $\lambda_{t,i}$ and $\lambda_{r,i}$ are the eigenvalues of the smooth-lens Jacobian $\bm A_i$, and $\mu_{0,i}$ is the reference magnification. All quantities are evaluated at the unperturbed image. The density term describes isotropic focusing by the local subhalo convergence $\kappa_{{\rm s},i}$. The tides term describes directional stretching, with shear $\gamma_{{\rm s},i}=\bar\kappa_{\rm s}(<b_i)-\kappa_{\rm s}(b_i)$, where $b_i$ is the angular halo--image separation and $\bar\kappa_{\rm s}$ is the enclosed mean convergence. The angle $\phi_i$ is measured from the radial eigenvector to the halo-to-image direction. The drift term describes the image displacement $\delta\bm\theta_i\simeq\bm A_i^{-1}\bm\alpha_{{\rm s},i}$ across the host magnification gradient, where $\bm\alpha_{{\rm s},i}$ is the subhalo deflection. Near the tangential critical curve, $|\lambda_t|\ll\lambda_r$ with $\lambda_r>0$, hence responses to the subhalo are amplified. In the compact-mass limit, the deflection falls as $b^{-1}$ and the tide as $b^{-2}$, allowing strong differential magnification at a modest image displacement~\cite{Metcalf:2001ap}.
The derivation of Eq.~(\ref{eq:response}), including the local convergence--shear response~\cite{Rozo:2005ku} and image drift, is given in the Appendix.

To demonstrate the effect of a dense subhalo on the triplet images, we show a controlled example in Fig.~\ref{fig:case}. We place a core-collapsing SIDM halo at the position marked with a star. The halo has a reference mass of \(1\times10^9\,\Msun\), concentration \(c_{200}=17\), and \(\tau=0.9\). The three bar groups show the density, tidal, and drift terms in Eq. (2) for images A, B, and C in purple, orange, and blue, respectively. For image A, the small \(|\lambda_{t,A}|\) amplifies the tangential response, and the positive projection of the first-order shift along the macro-model log-magnification gradient (cyan arrow) makes drift the largest brightening term. The downward black arrow shows A's displacement from the full lens equation. For image B, the first-order shift projects against the local log-magnification gradient, so drift gives the largest negative contribution. The tide reinforces the dimming because B is a minimum with \(\lambda_{t,B}>0\) and \(\cos 2\phi_B<0\) at \(\phi_B\simeq94.1^\circ\). The full lens solution gives flux factors of \(1.56\), \(0.85\), and \(1.08\) for A, B, and C relative to the macro model. These changes raise \(q=(F_A+F_C)/F_B\) from \(1.39\) to \(2.38\), driving \(R_{\rm cusp}^{\rm signed}=(1-q)/(1+q)\) from \(-0.164\) to \(-0.41\).

To explore how this subhalo affects $\Rhat$ and when it explains the observation, we scan its position over the displaced range in Fig.~\ref{fig:maps}. For each position, we illustrate $\Rhat$ with color maps, considering CDM, SIDM, and SIDM2c in the left, middle, and right panels, respectively. For SIDM and SIDM2c, we consider $\tau=0.9$ and find viable parameter regions satisfying $-0.6<\Rhat<-0.4$, as enclosed by orange contours. We further require the position shift of each image relative to its reference point to be smaller than $0.1''$, which shrinks the viable region into the one enclosed by solid orange curves. At this fixed $\tau$, the SIDM2c enclosed working area is consistently larger than in SIDM, suggesting that the displacement requirement selects more dense subhalos. CDM fails this single-halo test, and no viable parameter region is identified. 

\begin{figure*}[tbp]
 \includegraphics[width=\columnwidth]{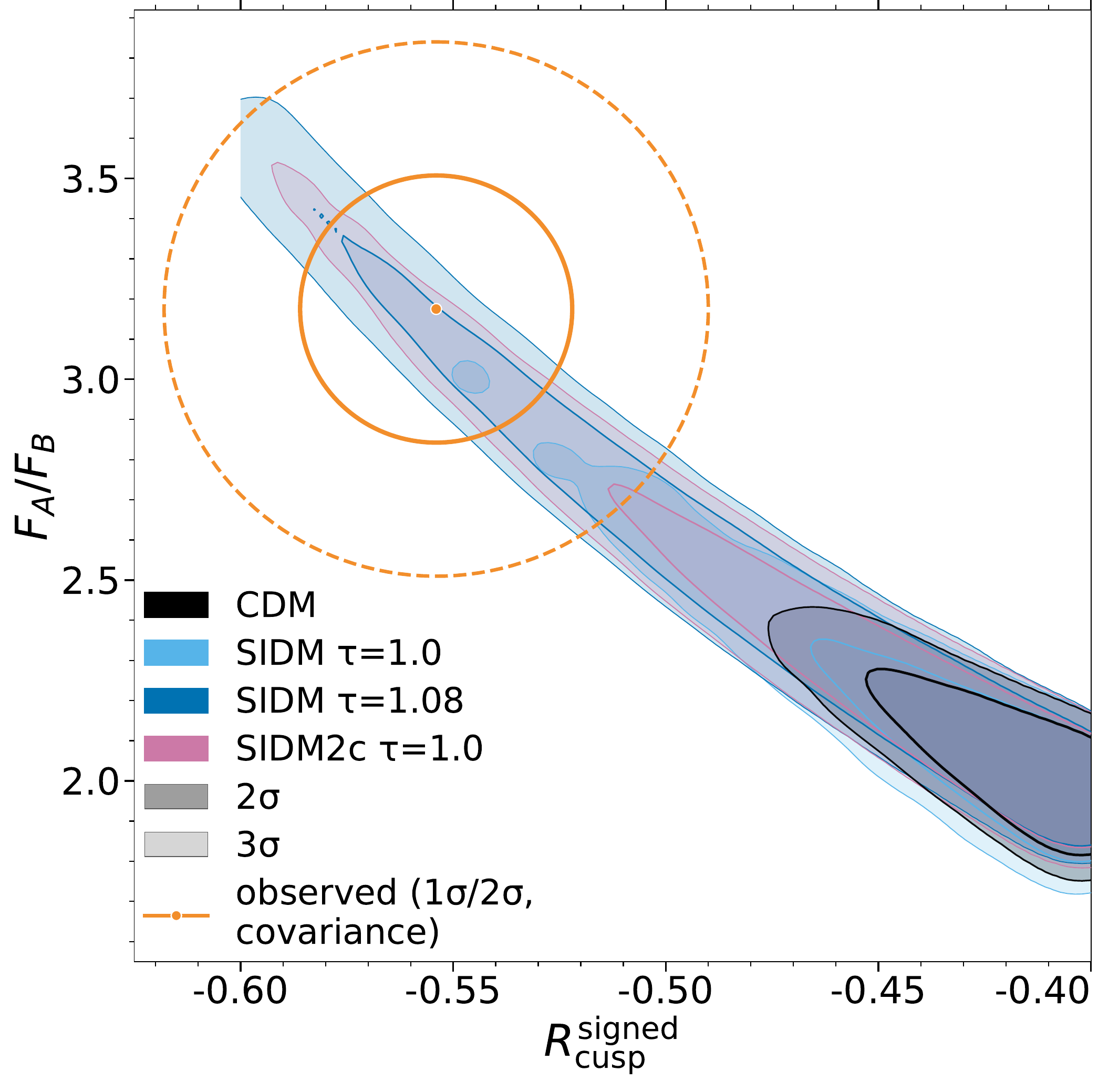}
 \includegraphics[width=\columnwidth]{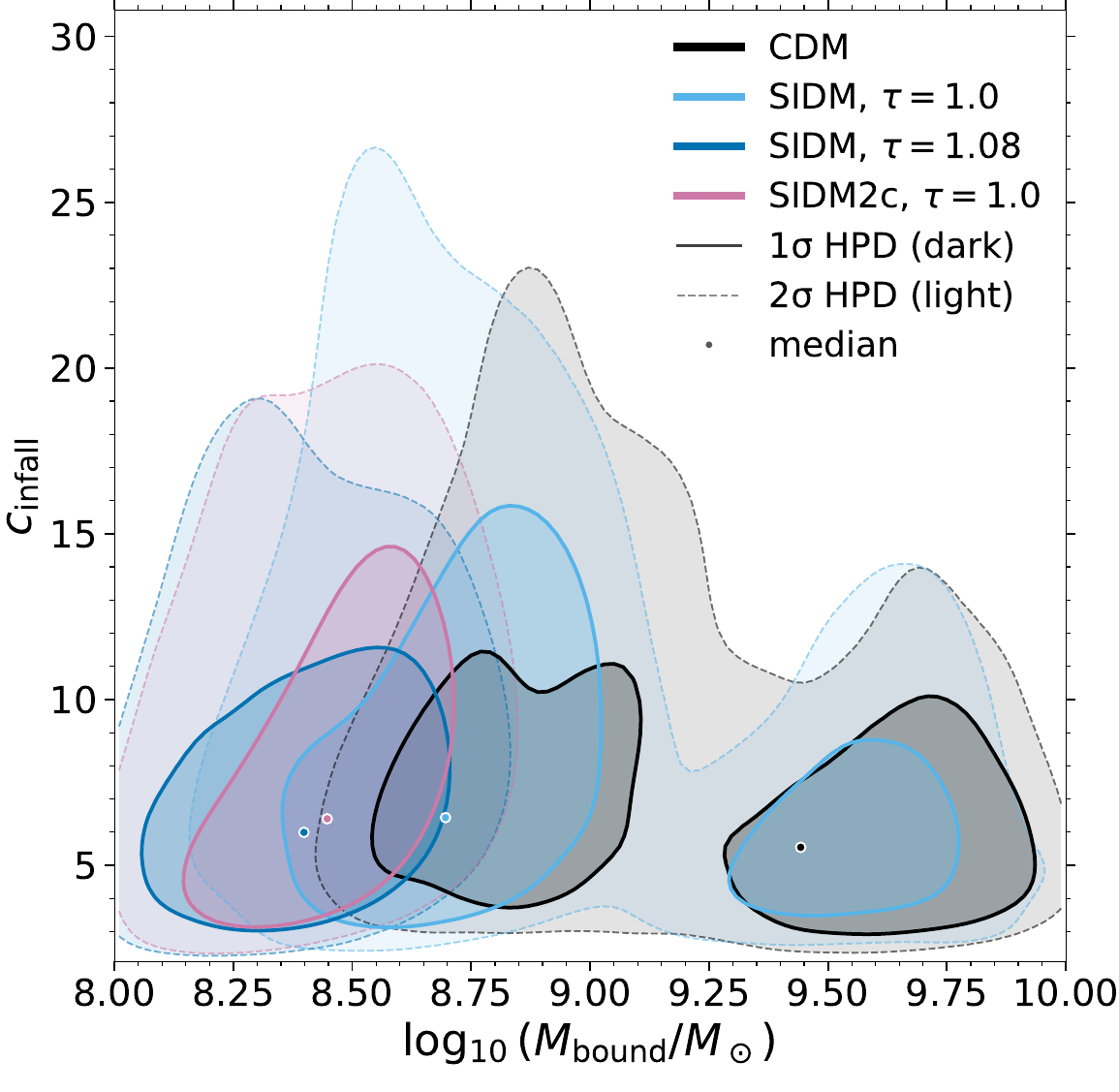}
 \caption{{\it Left:} Joint distributions of $R_{\mathrm{cusp}}^{\mathrm{signed}}$ and $F_A/F_B$ for four-image realizations satisfying Eq.~\eqref{eq:selection}. The orange point marks the J1042 measurement $(-0.554,\,3.18)$. Solid and dashed ellipses show the adopted $1\sigma$ and $2\sigma$ observational error scales. {\it Right:} Bound mass vs infall concentration distribution for the samples as on the left. Dark and light-filled regions enclose 68\% and 95\% of the displayed distributions. CDM and SIDM $\tau=1$ distributions are bimodal because at least two halos work simultaneously to explain the observation. Gravothermal evolution allows SIDM perturbers with lower initial concentrations to succeed while producing the compact inner mass distribution required for the anomaly.
 }
 \label{fig:j1042-joint-flux}
\end{figure*}

\emph{Distribution of realistic samples.}
Beyond the controlled example, we quantify the probability of occurrence in CDM and SIDM based on a realistic subhalo population. We sample subhalos in the host lens halos using a subhalo mass function $dN/dM\propto M^{-1.9}$ at infall~\cite{2011ApJ...741...13Y,Gannon:2025nhr}, a concentration-mass relation with a scatter of 0.11 dex, and tidal evolution as in Ref.~\cite{Du:2025xqi}. This effectively suppresses massive subhalos in central lens regions, which significantly reduces the occurrence probability. SIDM subhalos are obtained by mapping the tidally evolved CDM subhalos, based on their NFW scale parameters and the $\tau$ set by hand. 

For each realization, we perform ray tracing and select four-image configurations satisfying
\begin{equation}
 -0.6<\Rhat<-0.4,
 \qquad d_{\rm rms}<0.1'',
 \label{eq:selection}
\end{equation}
where $d_{\rm rms}$ is the root-mean-square displacement of the four images from the reference configuration. 
We consider three representative core-collapsing phases $\tau=0.8$, $1.0$, and $1.08$. Because successful CDM realizations are rare, we use sequential Monte Carlo~\cite{DelMoral_2006} to sample configurations and track their probability under the original subhalo population.

Figure~\ref{fig:j1042-joint-flux} illustrates the $(F_A/F_B)-\Rhat$ (left) and mass-concentration (right) distributions of samples that pass the selections. 
On the left panel, we show that SIDM samples have a much higher occurrence of large $F_A/F_B$ within the $2\sigma$ range favored by observations. Their distributions also extend towards more negative $\Rhat$ than in CDM, suggesting stronger competence in addressing more extreme $\Rhat$ observations. 

The right panel shows the bound masses $M_{\rm bound}$ and infall concentrations $c_{\rm infall}$. In all scenarios, approximately 95\% of successful perturbers have bound masses in the range $10^8$--$10^{10}\Msun$, implying that a sufficiently massive subhalo is needed to produce a large enough flux-ratio anomaly to align with the extreme observation. 
Denser SIDM subhalos allow explaining the observation with slightly lower masses, but the 1 and 2 $\sigma$ contours overlap significantly with the CDM ones. Intriguingly, the CDM and SIDM $\tau=1$ cases show bimodal $1\sigma$ distributions, suggesting the potential presence of two subhalos working together to explain the observation. 
To test whether one subhalo is sufficient, we enumerate over all the working samples, loop over their contributing subhalos, and check if our requirements can be satisfied by considering just one subhalo. Our results confirm this expectation, and we report the fraction of cases explained by a single subhalo, $f_1$, in Table~\ref{tab:j1042_prob_displacement}. 

This preferred mass window clarifies the SIDM result of Ref.~\cite{Hou:2026tsl}, where the adopted SIDM model primarily leads to collapsed halos below $10^8\Msun$, leaving J1042 anomalous. The same reference also favors fuzzy dark matter with granule masses of $\sim10^6$--$10^7\Msun$. In that case, granules must collectively explain a large flux imbalance, likely due to a significant imbalance in granule numbers across the images.

\begin{table}[t]
\caption{Occurrence probabilities of J1042-like four-image configurations with $-0.6<\Rhat<-0.4$. The displacement cut requires $d_{\rm rms}<0.1''$. Uncertainties are sampling errors. $f_1$ is the fraction of successful realizations reproducible by a single constituent subhalo.}
\label{tab:j1042_prob_displacement}
\centering
\footnotesize
\setlength{\tabcolsep}{3pt}
\begin{ruledtabular}
\begin{tabular}{lcccc}
Model & $\tau$ & With cut & Without cut & $f_{1}$   \\ \hline
CDM & --- & $(4.9\pm0.9)\times10^{-10}$ & $(8.1\pm2.8)\times10^{-5}$ & 0.0\% \\ \hline
SIDM & 0.8 & $(3.4\pm0.5)\times10^{-9}$ & $(1.0\pm0.1)\times10^{-4}$ & 0.0\% \\
 & 1.0 & $(2.5\pm0.5)\times10^{-8}$ & $(4.6\pm1.0)\times10^{-4}$ & 2.4\% \\
 & 1.08 & $(1.6\pm0.2)\times10^{-5}$ & $(3.2\pm0.2)\times10^{-4}$ & 56.2\% \\ \hline
SIDM2c & 0.8 & $(1.2\pm0.2)\times10^{-7}$ & $(3.8\pm0.9)\times10^{-4}$ & 18.9\% \\
 & 1.0 & $(4.1\pm0.4)\times10^{-6}$ & $(7.5\pm2.5)\times10^{-4}$ & 57.5\% \\
 & 1.08 & $(7.9\pm0.7)\times10^{-6}$ & $(3.3\pm0.3)\times10^{-4}$ & 57.9\% \\
\end{tabular}
\end{ruledtabular}
\end{table}

\emph{Occurrence of extreme cusp anomalies.}
We further estimate the probability of a J1042-like event as the weighted fraction of all subhalo realizations in a $2''\times2''$ field that meet the selection criteria. Table~\ref{tab:j1042_prob_displacement} summarizes the probabilities for CDM, SIDM, and SIDM2c with and without the $d_{\rm rms}$ cut.

We find that the occurrence probabilities increase with $\tau$ and are significantly higher than the CDM baselines, reaching a maximum enhancement of $3\times 10^4$ relative to CDM for the SIDM case with $\tau=1.08$. Removing the displacement constraint would significantly reduce these differences, as the CDM occurrence probability increases most strongly. 
Our selections are chosen relatively loosely to demonstrate the generic trends. If we further require the working samples to lie within the $2\sigma$ region of the $(F_A/F_B)-\Rhat$ distribution, the occurrence probability ratio can be boosted to over $10^6$, which augments the challenge to CDM. 

Interestingly, there seems to be a density threshold of the subhalo perturber, above which $f_1$ grows rather rapidly. In CDM and SIDM with $\tau=0.8$, no working samples can explain the observation with just one subhalo. This fraction increases rapidly between $\tau=1$ and $1.08$ in SIDM, and eventually nearly two thirds of the working samples can be explained by a single subhalo in both SIDM and SIDM2c at $\tau=1.08$. 
In the appendix, our more detailed investigation further shows that over $91.67\%$ of CDM realizations require at least 3 subhalos to explain the observation. Hence, diffuse subhalos struggle to explain the observation, and multiple of them need to work together, which lowers the occurrence probability. 

\emph{Summary and outlook.}
This work demonstrates how an extreme cusp anomaly system can probe dense substructure. Through realistic subhalo samples, we quantified the favored range of subhalo masses, concentrations, and alignments required to produce the observed flux imbalance. Comparisons between CDM and SIDM scenarios reveal that subhalos denser than in CDM can significantly increase the probability of occurrence while remaining consistent with astrometric constraints. 

Testing SIDM with a larger sample requires predictions for subhalo abundance and mass-dependent collapse phases. While the current work focuses on one well-measured benchmark, a future sample of anomalous cusp systems across different opening angles and flux imbalances would jointly probe a population of core-collapsed subhalos, help discriminate SIDM from other potential models, and constrain the viable SIDM model parameter space.

{\it Acknowledgments.}
We thank Yiping Shu and Yue-Lin Sming Tsai for helpful discussion. 
The authors used generative AI tools for code-assistance and language editing during software and manuscript development.
The scientific content, results, and conclusions were designed, verified, and approved by the authors. This work is supported in part by the National Natural Science Foundation of China (No. 12588101).

\bibliography{references}

\appendix
\raggedbottom
\makeatletter
\@booleanfalse\balancelastpage@sw
\makeatother
\section{Additional Details About J1042}
W2M J1042+1641 (hereafter J1042) is a strongly lensed, dust-reddened quasar selected from the WISE--2MASS sample, at a source redshift of $z_s=2.517$ and a lens redshift of 
$z_l\simeq0.599$ 
\cite{Matsuoka:2018,Glikman_2023,Keeley:2025oig}. 
Hubble Space Telescope (HST) imaging reveals four quasar 
images and an Einstein ring formed by the lensed host galaxy. 
Following the image labeling of Ref.~\cite{Glikman_2023}, images A, B, and C form a cusp configuration, with D being the more distant counterimage. 
A smooth lens model including a singular isothermal ellipsoid, external shear, and the observed companion galaxy GX reproduces the image configuration but fails to account for the unusually high flux of image A relative to the other images \cite{Glikman_2023}.

\begin{figure}[!tbp]
    \centering
    \includegraphics[width=0.7\columnwidth]
    {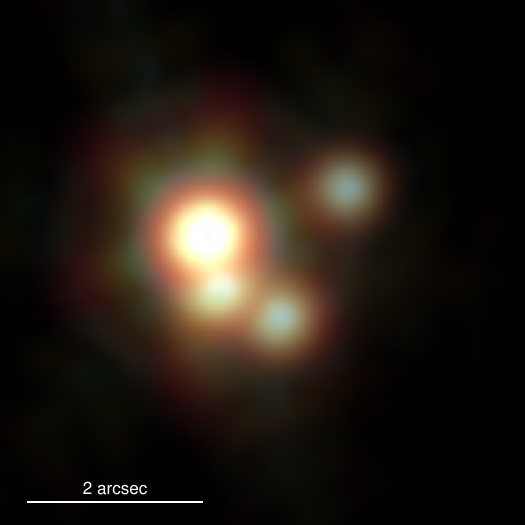}
    \caption{False-color JWST/MIRI composite of
    W2M J1042+1641, constructed from observations
    in the F560W, F1280W, F1800W, and F2550W filters.
    The exceptionally bright image A illustrates
    the pronounced flux-ratio anomaly of this system.}
    \label{fig:j1042_miri}
\end{figure}

The flux-ratio anomaly in J1042 persists across a broad wavelength range, from X-ray and optical to infrared and millimeter observations, as summarized in Table~\ref{tab:j1042_en} \cite{Walton:2022vgo,DES:2022dvw,Glikman_2023,Keeley:2024brx,Keeley:2025oig}. Although the anomaly generally weakens toward longer wavelengths, it remains pronounced in the warm-dust emission isolated from the JWST/MIRI observations \cite{Keeley:2025oig}. Given the reduced susceptibility of warm-dust emission to stellar microlensing, its anomalous flux ratios provide a particularly robust observational constraint on small-scale gravitational perturbations. The wavelength dependence of the anomaly may also reflect differences in the spatial extent of the emitting regions.

\begin{table}[t]
    \centering
    \caption{Representative observed cusp ratios of J1042 
    inferred from published flux measurements.}
    \label{tab:j1042_en}

    \small
    \setlength{\tabcolsep}{4pt}
    \renewcommand{\arraystretch}{1.15}

    \begin{tabular}{lcc}
        \hline\hline
        Band / emission component 
        & $R_{\rm cusp}^{\rm signed}$ & Reference \\
        \hline

        Chandra X-ray 
        & $-0.776\pm0.049$ & \cite{Walton:2022vgo} \\

        HST F814W 
        & $-0.758\pm0.016$ & \cite{DES:2022dvw} \\

        HST F160W 
        & $-0.842\pm0.005$ & \cite{Glikman_2023} \\

        JWST F560W 
        & $-0.756\pm0.010$ & \cite{Keeley:2025oig} \\

        JWST F2550W 
        & $-0.575\pm0.011$ & \cite{Keeley:2025oig} \\

        JWST warm dust 
        & $-0.554\pm0.032$ & \cite{Keeley:2025oig} \\

        ALMA Band 6 
        & $-0.371\pm0.065$ & \cite{Glikman_2023} \\

        \hline\hline
    \end{tabular}
\end{table}
\section{Details of the macro lens model}

We adopt a flat $\Lambda$CDM cosmology with $H_0=70\ \mathrm{km\,s^{-1}\,Mpc^{-1}}$, $\Omega_m=0.3$, and $\Omega_\Lambda=0.7$. The lens and source redshifts are $z_l=0.599$ and $z_s=2.517$.

In the thin-lens approximation, a source at angular position $\boldsymbol{\beta}$ is mapped to an image at $\boldsymbol{\theta}$ by
\begin{equation}
\boldsymbol{\beta}=\boldsymbol{\theta}-\boldsymbol{\alpha}(\boldsymbol{\theta}),
\qquad
\boldsymbol{\alpha}=\nabla_\theta\psi,
\end{equation}
where $\psi(\boldsymbol{\theta})$ is the lens potential and $\boldsymbol{\alpha}$ the deflection angle. The convergence and shear are
\begin{equation}
\kappa=\frac{1}{2}\nabla^2\psi,
\qquad
\gamma_1=\frac{1}{2}\left(\psi_{,11}-\psi_{,22}\right),
\qquad
\gamma_2=\psi_{,12},
\end{equation}
and the magnification follows from the Jacobian of the mapping,
\begin{equation}
\begin{aligned}
    \mu&=\frac{1}{\det(\partial\boldsymbol{\beta}/\partial\boldsymbol{\theta})}
=\frac{1}{(1-\kappa)^2-\gamma^2},\\
\gamma^2&=\gamma_1^2+\gamma_2^2.
\end{aligned}
\end{equation}
Images form where $\det(\partial\boldsymbol{\beta}/\partial\boldsymbol{\theta})=0$, i.e. on the critical curves; their mapping to the source plane defines the caustics. 

The smooth mass distribution is described by the fiducial SIE+$\gamma$+GX model of Glikman et al.~\cite{Glikman_2023}. The main lens G is a singular isothermal ellipsoid (SIE) with axis ratio $q=1-e\le1$ and position angle $\theta_e$. In coordinates aligned with its major and minor axes, the convergence is
\begin{equation}
\kappa_\mathrm{SIE}(x,y)=\frac{b\sqrt{q}}{2\sqrt{q^2x^2+y^2}},
\label{eq:SIE}
\end{equation}
where $b$ is the circularized Einstein radius,
\begin{equation}
b=4\pi\left(\frac{\sigma_v}{c}\right)^2\frac{D_{ls}}{D_s},
\end{equation}
and $\sigma_v$ is the velocity dispersion. For $q=1$, Eq.~(\ref{eq:SIE}) reduces to the singular isothermal sphere (SIS), $\kappa=b/(2|\boldsymbol{\theta}|)$, with deflection $\boldsymbol{\alpha}=b\,\boldsymbol{\theta}/|\boldsymbol{\theta}|$. An external shear $\gamma$ with position angle $\theta_\gamma$ is included, and the nearby perturber GX is modeled as an SIS at the lens redshift with velocity dispersion $\sigma_{GX}$, located $1.67''$ from G and $0.94''$ from image A. We use the best-fit SIE+$\gamma$+GX parameters of~\citet{Glikman_2023} (their Table 6); Table~\ref{tab:macroA} collects the adopted values.

With $\sigma_v=223.2\ \mathrm{km\,s^{-1}}$, the spherical isothermal approximation gives the host halo mass
\begin{equation}
M_{200,\mathrm{h}}=\frac{\sqrt{2}\,\sigma_v^3}{5\,G\,H(z_l)}
\simeq7.526\times10^{12}\,\Msun,
\end{equation}
where $H(z_l)\simeq97.2\ \mathrm{km\,s^{-1}\,Mpc^{-1}}$. The Dutton and Macci\`o \cite{Dutton:2014xda} median relation gives $c_\mathrm{h}\simeq5.428$, $r_{200,\mathrm{h}}\simeq324.88\ \mathrm{kpc}$, and $r_{s,\mathrm{h}}\simeq59.86\ \mathrm{kpc}$. Subhalo projected positions are restricted to a disk of radius $\theta_\mathrm{ap}=2''$ around the lens center, corresponding to $R_\mathrm{ap}=13.3606\ \mathrm{kpc}$ and $S_\mathrm{ap}=560.80\ \mathrm{kpc^2}$; the line-of-sight coordinate is integrated out.

\begin{table}[htbp]
\centering
\small
\caption{Best-fit SIE+$\gamma$+GX macromodel parameters from Glikman et al.~\cite{Glikman_2023} (Table 6). The SIE describes the main lens G, GX is an SIS at the lens redshift, and $\gamma$ is the external shear. Position angles are east of north.}
\label{tab:macroA}
\begin{tabular}{@{}ll@{}}
\hline
Parameter & Value \\
\hline
$\sigma_v$ [$\mathrm{km\,s^{-1}}$] & $223.2^{+1.3}_{-1.1}$ \\
$e=1-q$ & $0.43^{+0.05}_{-0.03}$ \\
$\theta_e$ [deg] & $24.9^{+1.5}_{-1.2}$ \\
$\gamma$ & $0.08^{+0.02}_{-0.01}$ \\
$\theta_\gamma$ [deg] & $-75.5^{+5.3}_{-3.3}$ \\
$\sigma_{GX}$ [$\mathrm{km\,s^{-1}}$] & $46.5^{+4.9}_{-3.9}$ \\
\hline
\end{tabular}
\end{table}

\section{Dark matter models and profiles}

We consider three dark matter scenarios: cold dark matter (CDM), self-interacting dark matter (SIDM), and two-component SIDM with mass segregation (SIDM2c). The differences in their internal halo structures provide distinct predictions for the gravitational lensing perturbations induced by dark matter subhalos.

For CDM, we adopt the Navarro--Frenk--White (NFW) density profile, 
\begin{equation}
\rho_{\rm CDM}(r)=\frac{\rho_{s,0}}{(r/r_{s,0})(1+r/r_{s,0})^2},
\label{eq:app_nfw}
\end{equation}
where $\rho_{s,0}$ and $r_{s,0}$ are the characteristic density and scale radius of the reference CDM halo.

For the evolution and historical profiles of SIDM and SIDM2c, we can analytically describe them  by introducing a dimensionless gravothermal phase $\tau = t/t_c$, where t is the halo’s evolution time and tc is its core-collapse time. For dark matter–only halos, the core-collapse time can be written as: 
\begin{equation}
    t_c=\frac{150}{C}\frac{1}{(\sigma_{\rm eff}/m)\rho_{s,0}r_{s,0}}\frac{1}{\sqrt{4\pi G\rho_{s,0}}}
\end{equation}
where $\sigma_{\rm eff}/m$ is the effective self-interaction cross section per unit mass, and $C=0.75$ is a calibrated normalization~\cite{Yang:2023jwn,Outmezguine:2022bhq}

Regarding specific density profiles, we use the parametric model proposed by Yang et al.~\cite{Yang:2023jwn}  and further extended by ~\citet{Hou:2025gmv} and ~\citet{Yang:2025xsp} to describe them:
\begin{equation}
    \rho_{\rm PSIDM}(r,\tau)=\frac{\rho_s}{\left[ (\frac{r}{r_s})^4+(\frac{r_c}{r_s})^4 \right]^{\frac{\gamma}{4}} \left[ 1+(\frac{r}{r_s})^{\beta} \right]^{\frac{3-\gamma}{\beta}}},
 \label{eq:app_psidm}
\end{equation}
where $\rho_s$, $r_s$, $r_c$, $\beta$ and $\gamma$ are functions of the phase parameter $\tau \in (0,1.08]$, and the fitting formulae are chosen according to the dark matter model.

For a spherical subhalo, the reduced deflection at projected radius \(R\) is proportional to \(M_{\mathrm{2D}}(<R)/R\), where \(M_{\mathrm{2D}}(<R)\) is the enclosed projected mass. We use the analytic NFW lensing expressions for CDM and the prescription of ~\citet{Hou:2025gmv} for SIDM. For SIDM2c, we project the density in Eq.~\eqref{eq:app_psidm} along the line of sight and compute the deflection from the resulting enclosed mass.

\begin{figure}[!tbp]
\centering
\includegraphics[width=\columnwidth,height=0.56\textheight,keepaspectratio]{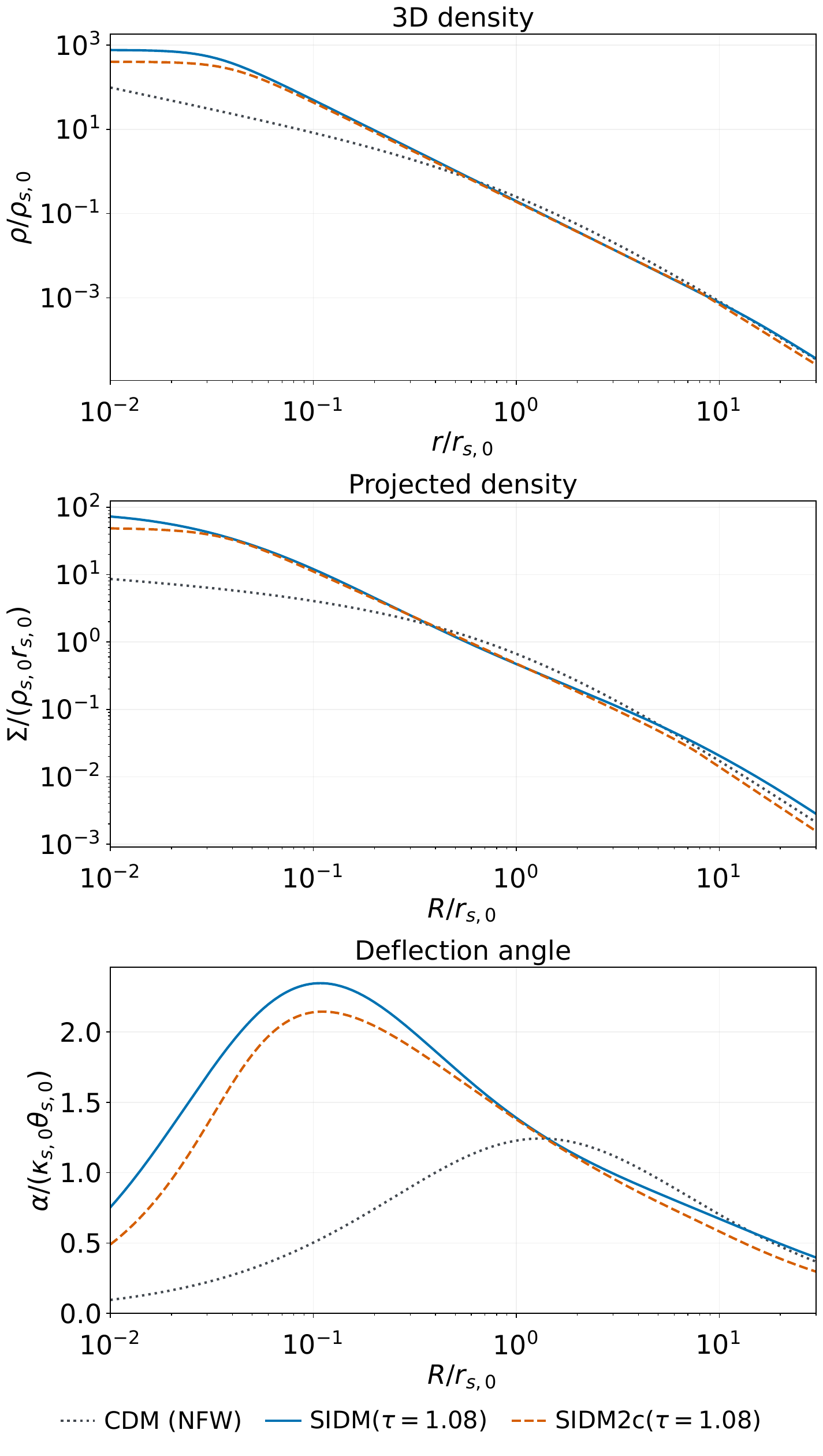}
\caption{Normalized radial profiles of CDM, SIDM, and SIDM2c subhalos. The initial NFW scale radius \(r_{s,0}\) and scale density \(\rho_{s,0}\) correspond to the reference halo with \(M_{200,\mathrm{ref}}=1.35\times10^9\,h^{-1}M_\odot\) and \(c_{200,\mathrm{ref}}=11.00\), adopting \(h=0.7\). The three panels show the normalized three-dimensional density \(\rho/\rho_{s,0}\), projected surface density \(\Sigma/(\rho_{s,0}r_{s,0})\), and reduced deflection angle \(\alpha/(\kappa_{s,0}\theta_{s,0})\), respectively. The three-dimensional radius \(r\) and projected radius \(R\) are both expressed in units of \(r_{s,0}\), with \(\kappa_{s,0}=\rho_{s,0}r_{s,0}/\Sigma_{\rm crit}\) and \(\theta_{s,0}=r_{s,0}/D_l\). The dotted gray curve shows CDM (NFW), and the solid blue and dashed orange curves show SIDM and SIDM2c at \(\tau=1.08\), respectively. Both interacting models reach peak deflection at \(R/r_{s,0}\approx0.11\), with peak values above that of CDM. }
\label{fig:DM model compare}
\end{figure}

Figure~\ref{fig:DM model compare} compares the normalized three-dimensional density, projected surface density, and reduced deflection for a common NFW reference halo with \(M_{200,\mathrm{ref}}=1.35\times10^9\,h^{-1}M_\odot\) and \(c_{200,\mathrm{ref}}=11.00\). At \(\tau=1.08\), both interacting models have higher surface densities than CDM over \(0.01\le R/r_{s,0}\le0.1\). Their deflections peak near \(R/r_{s,0}\simeq0.11\), well inside the radius of the CDM peak.

\section{Subhalo groups with tidal effects}
This section of the appendix primarily describes how we construct comparable sub-halo distributions and the parameters we set. Following a similar approach in \texttt{pyHalo}, we aim to generate a subhalo distribution that closely approximates realistic cosmological environments while incorporating tidal effects. 

\subsection{Pre-infall mass distribution}
The pre-infall subhalo mass function adopted in pyHalo is
\begin{equation}
\frac{d^2N_\mathrm{sub}}{dm_\mathrm{sub}\,dA}
=\frac{\Sigma_\mathrm{sub}}{m_0}\left(\frac{m_\mathrm{sub}}{m_0}\right)^{\alpha}
F(M_\mathrm{halo},z),
\end{equation}
\begin{equation}
\begin{aligned}
\log_{10}F(M_\mathrm{halo},z)
&=k_1\log_{10}\!\left(\frac{M_\mathrm{halo}}{10^{13}\Msun}\right)\\
&\quad +k_2\log_{10}(z+0.5),
\end{aligned}
\end{equation}
where $\Sigma_\mathrm{sub}=0.025\ \mathrm{kpc}^{-2}$ is the pyHalo default normalization, $\alpha=-1.9$, and $m_0=10^8\,\Msun$. The scaling function $F(M_\mathrm{halo},z)$ accounts for the redshift and host-mass dependence of the projected number density, with $k_1=0.55$ and $k_2=0.37$ \cite{Gannon:2025nhr}. Here $M_\mathrm{halo}\equiv M_{200}$ is the host halo mass, $m_\mathrm{sub}$ is the subhalo mass, $A$ is the projected area, and $z=z_l$ for this system. In the population below, $M_\mathrm{inf}$ denotes the infall value of $m_\mathrm{sub}$; we consider $10^8\le m_\mathrm{sub}/\Msun\le10^{10}$, and the normalization is applied before tidal evolution.

The number of infalling subhalos per realization follows a Poisson distribution,
\begin{equation}
\begin{aligned}
N_\mathrm{inf}&\sim\mathrm{Poisson}(\lambda_\mathrm{inf}),\\
\lambda_\mathrm{inf}&=S_\mathrm{ap}\int_{m_\mathrm{min}}^{m_\mathrm{max}}
\frac{d^2N_\mathrm{sub}}{dm_\mathrm{sub}\,dA}\,dm_\mathrm{sub}.
\end{aligned}
\end{equation}

Here $m_\mathrm{min}=10^8\,\Msun$ and $m_\mathrm{max}=10^{10}\,\Msun$. For these parameters, $\lambda_\mathrm{inf}\simeq13.58$. Given the number, masses are drawn independently from the normalized pre-infall mass function. Tidal evolution and the bound-mass threshold then determine how many subhalos enter the lensing calculation.

\subsection{Spatial distribution and infall history}
Subhalo positions in the central region can follow the projection of a cored NFW number-density profile,
\begin{equation}
\begin{aligned}
n_\mathrm{sub}(r)&\propto\frac{1}{(r+r_c)(r+r_{s,\mathrm{h}})^2},\\
r_c&=0.25\,r_{s,\mathrm{h}}\simeq14.96\ \mathrm{kpc}.
\end{aligned}
\end{equation}
The core describes the relative depletion of subhalos near the host center~\cite{Xu:2014dda,Jiang:2016yts}. Projecting along the line of sight gives the surface number density $\Sigma_n(R)$. The radial probability density is $p_R(R)\propto R\Sigma_n(R)$, normalized over $0\le R\le R_\mathrm{ap}$, and the azimuth is uniform on $[0,2\pi)$. The functional form follows the cored NFW profile implemented in lenstronomy \cite{Birrer:2018xgm}; its use as a subhalo number-density profile follows the \mbox{pyHalo} spatial distribution~\cite{Gilman:2019nap} . In this parameterization the radial prior is separable from mass and the tidal variables. The cored spatial distribution and the mass-loss distribution below together provide an approximate description of the central subhalo population.

The infall history uses an effective redshift distribution that includes both direct infall and indirect merging. The effective infall time absorbs the tidal preprocessing experienced in earlier hosts through an empirical calibration. The redshift difference $\Delta z=z_\mathrm{inf}-z_l$ follows a mass-dependent truncated normal distribution, with $0\le\Delta z\le15$ adopted here. Its location, width, and mass dependence follow the hybrid infall model of~\citet{Du:2025xqi}, with numerical ranges from the \mbox{pyHalo} calibration. The time since infall is $\Delta t=t(z_l)-t(z_\mathrm{inf})$.

\begin{figure}[!tbp]
\centering
\includegraphics[width=\columnwidth]{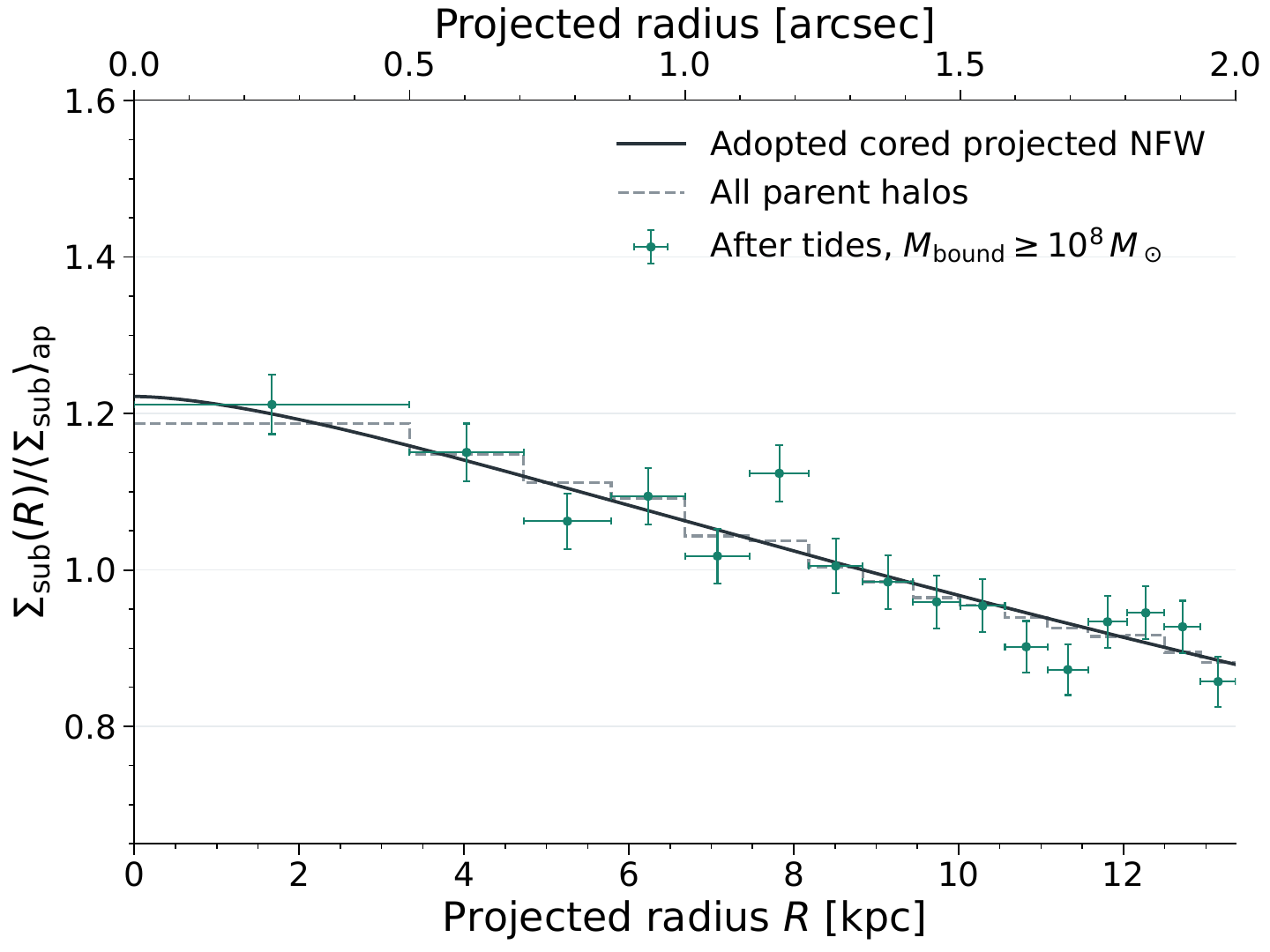}
\caption{Radial distribution of the projected subhalo number density, $\Sigma_{\rm sub}(R)$, normalized by its mean within the adopted aperture, $\langle\Sigma_{\rm sub}\rangle_{\rm ap}$. The solid curve shows the adopted cored projected NFW profile, while the dashed histogram represents the full parent halo population before tidal evolution. The green points show the resulting subhalo population after accounting for tidal evolution, retaining halos with a bound mass of $M_{\rm bound}\geq10^8\,M_\odot$. The horizontal error bars indicate the radial bin widths. The lower and upper axes show the projected physical and angular distances from the host halo center, respectively. The normalized radial distribution is largely preserved after tidal evolution.}
\label{fig:post_tidal_spatial}
\end{figure}

\subsection{Infall concentration}
The concentration at infall is set by the infall mass and redshift. We denote the median relation by $c_D(M_\mathrm{inf},z_\mathrm{inf})$, using the Dutton and Macci\`o \cite{Dutton:2014xda} $M_{200}$--$c_{200}$ fit and its redshift evolution. Masses are converted from $h^{-1}\Msun$ with $h=0.7$ and expressed in physical $\Msun$. Scatter is applied to $\log_{10}c_\mathrm{inf}$, and the distribution is conditionally normalized within the concentration range of the tidal calibration:
\begin{equation}
\begin{aligned}
\log_{10}c_\mathrm{inf}
&\mid(M_\mathrm{inf},z_\mathrm{inf})\\
&\sim\mathcal{N}_{[\log_{10}2,\,\log_{10}384]}\\
&\quad\times\left(\log_{10}c_D(M_\mathrm{inf},z_\mathrm{inf}),\sigma_c^2\right),\\
\sigma_c&=0.11\ \mathrm{dex}.
\end{aligned}
\end{equation}
Here $\mathcal{N}_{[a,b]}$ denotes a normal distribution renormalized over $[a,b]$. This definition retains the correlation of concentration with infall mass and infall history.

\subsection{Tidal mass loss and the active population}
\begin{figure}[!tbp]
\centering
\includegraphics[width=\columnwidth]{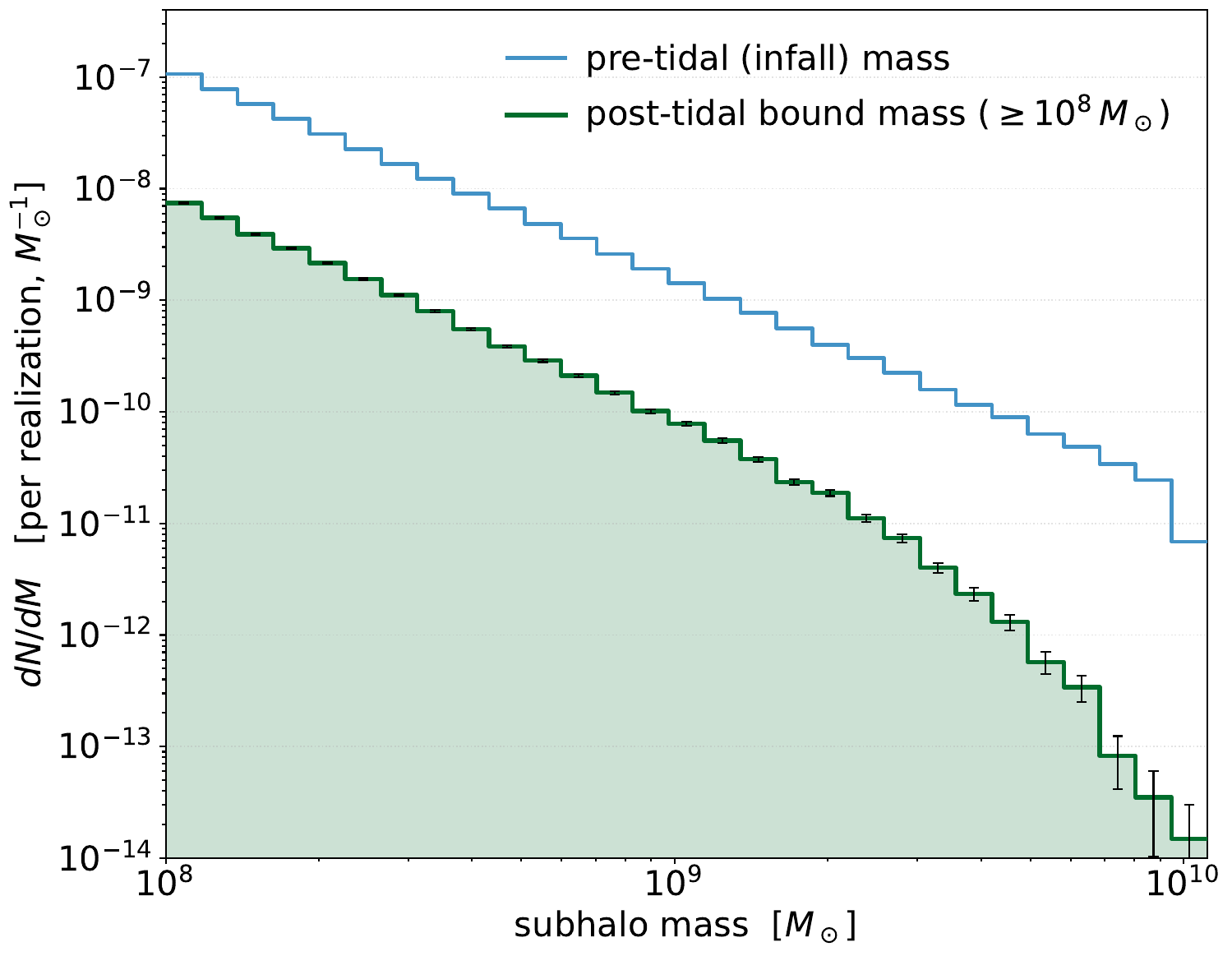}
\caption{Pre-tidal (infall) and post-tidal bound mass distributions of the subhalo population within the \(2''\) aperture, per unit mass and per realization. The blue histogram shows the infall mass function; the green histogram shows the bound masses after tidal evolution, restricted to \(M_\mathrm{bound}\ge10^8\,M_\odot\). Error bars indicate the Poisson uncertainty. Tidal evolution suppresses the distribution, particularly at low masses.}
\label{fig:post_tidal_mass}
\end{figure}

The host tidal field strips the outer, weakly bound material of a subhalo, and pericentric passages and tidal heating further reduce the remaining mass. We model the tidal evolution using the empirical treatment of Du et al.~\cite{Du:2025xqi}, calibrated against the semi-analytic Galacticus model~\cite{Benson:2010kx} and implemented in \mbox{pyHalo}~\cite{Gilman:2019nap}. The bound mass is $M_\mathrm{bound}=f_bM_\mathrm{inf}$, where $f_b\le1$ is the fraction of the infall mass that remains bound after tidal evolution. Objects with $M_\mathrm{bound}<M_\mathrm{dis}=5\times10^3\,\Msun$ are treated as disrupted, and only subhalos with $M_\mathrm{bound}\ge M_\mathrm{cut}=10^8\,\Msun$ enter the lensing calculation. Subhalos with $M_\mathrm{dis}\le M_\mathrm{bound}<M_\mathrm{cut}$ are excluded from the lensing calculation but are not treated as disrupted. The resulting bound-mass function follows from the infall mass function and the tidal mass-loss distribution~\cite{Du:2025xqi}; Figure~\ref{fig:post_tidal_mass} shows the pre-tidal and post-tidal mass distributions. The calibration covers the relevant ranges of $\Delta t$, $c_\mathrm{inf}$, and $c_\mathrm{h}$ for this system and is defined for a 30 kpc projected region; applying it at $R<R_\mathrm{ap}$ assumes separability.

Under independent subhalo evolution, the active count is Poisson:
\begin{equation}
\begin{aligned}
N_\mathrm{active}&\sim\mathrm{Poisson}(\Lambda_\mathrm{active}),\\
\Lambda_\mathrm{active}&=\lambda_\mathrm{inf}\,\mathrm{Pr}(M_\mathrm{bound}\ge M_\mathrm{cut}).
\end{aligned}
\end{equation}
For this system, $\Lambda_\mathrm{active}\simeq0.85$ ($\mathrm{Pr}\simeq0.06$): the expected count is 0.85 per realization, so the active population is sparse. The same threshold reshapes the mass, concentration, and infall-time distributions of the active subhalos, and hence the probability that a subhalo perturbs the image.

\subsection{Mapping to lensing profiles}
The remaining bound mass sets the mass scale of the effective lensing profile:
\begin{equation}
M_\mathrm{eff}=M_\mathrm{bound},\qquad
c_\mathrm{ref}=c_\mathrm{inf},\qquad
z_\mathrm{ref}=z_\mathrm{inf}.
\end{equation}
The reference scale radius follows from the remaining mass and the infall concentration:
\begin{equation}
\begin{aligned}
r_{200,\mathrm{ref}}&=\left[\frac{3M_\mathrm{eff}}{800\pi\rho_\mathrm{crit}(z_\mathrm{inf})}\right]^{1/3},\\
r_{s,\mathrm{ref}}&=\frac{r_{200,\mathrm{ref}}}{c_\mathrm{ref}}.
\end{aligned}
\label{eq:app_refscale}
\end{equation}
CDM uses the NFW profile of Eq.~\eqref{eq:app_nfw} with these scales, normalized so that $M(<r_{200,\mathrm{ref}})=M_\mathrm{eff}$. For SIDM and SIDM2c, this corresponding NFW profile serves as the initial condition; following ~\citet{Hou:2025gmv} and ~\citet{Yang:2025xsp}, we evolve it to the fixed phase $\tau$ adopted for each model and adopt the resulting density as the subhalo profile.

All active subhalos are placed in the same lens plane at $z_l$, with the geometry set by $(z_l,z_s)$. The $z_\mathrm{inf}$ in Eq.~(\ref{eq:app_refscale}) is used for the reference internal density and scale radius, separately from the lens geometry. The macromodel is fixed to the main-lens SIE, a companion singular isothermal sphere (SIS), and external shear. Subhalo deflections are added directly in this plane.

The parameters are therefore chosen to be representative of mainstream settings rather than exact cosmological measurements. Our goal is a relative comparison among models, not an exact event probability, and a consistent parameter set across models is adequate for that comparison.

\section{First-order magnification perturbations at fixed source position}

\begin{figure*}[!t]
\centering
\includegraphics[width=\textwidth]{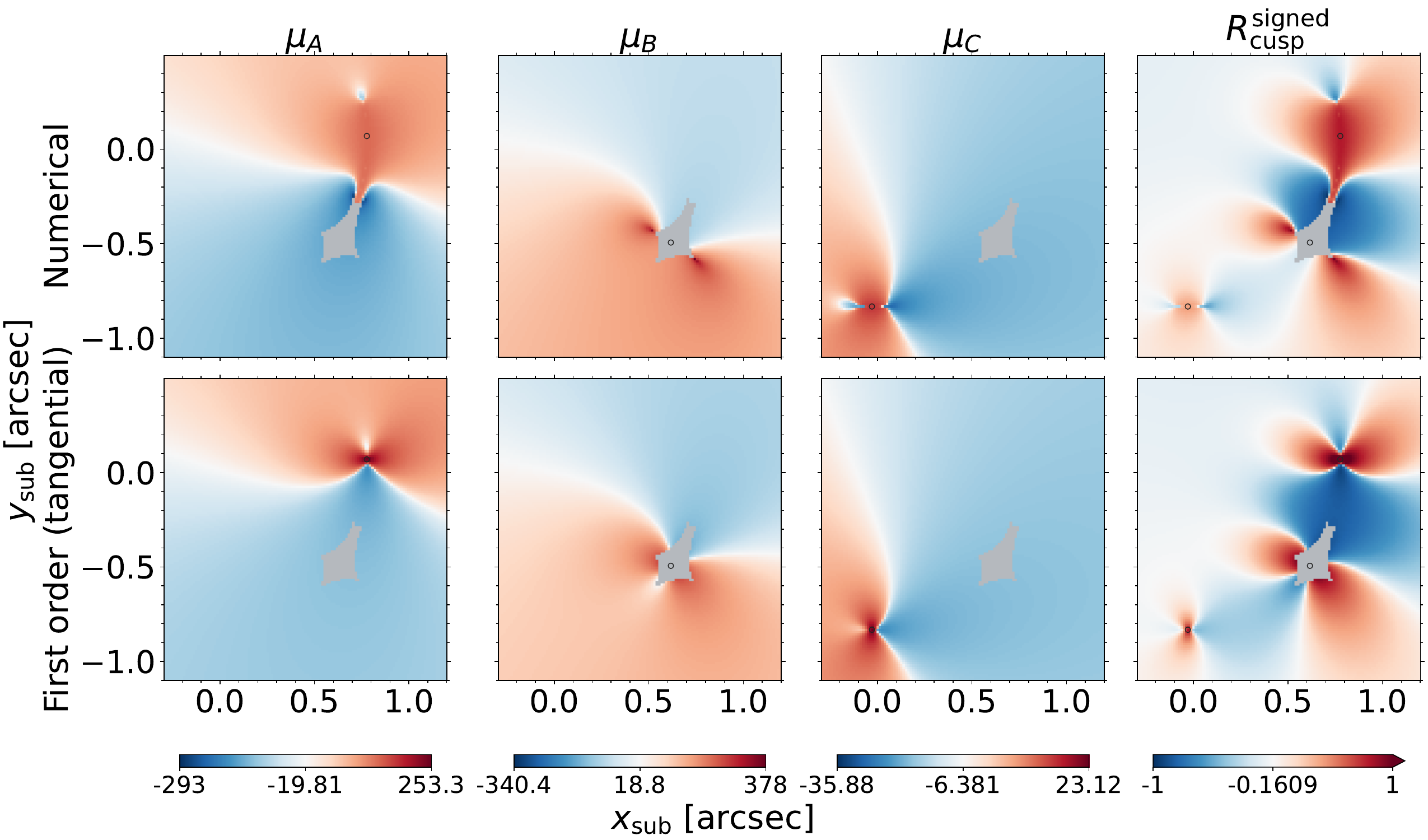}
\caption{Comparison between first-order perturbative predictions and full ray tracing at fixed source position for J1042. Panels (a)--(c) show the fractional magnification changes of images A, B, and C, respectively; panel (d) shows the signed cusp relation $R_{\rm cusp}^{\rm signed}$}
\label{fig:numerical versus linear}
\end{figure*}

We have derived the variation in magnification for images near the critical curve following the addition of a sub-halo. Assuming that the change in image displacement caused by the addition of the sub-halo can be treated as a perturbation. we consider the lens equation at fixed source position $\boldsymbol\beta$:
\begin{align}
 \boldsymbol\beta &= \boldsymbol\theta_0-\boldsymbol\alpha_0(\boldsymbol\theta_0),\notag\\
 \boldsymbol\beta &= \boldsymbol\theta_0+\delta\boldsymbol\theta
 -\boldsymbol\alpha_0(\boldsymbol\theta_0+\delta\boldsymbol\theta)\notag\\
 &\quad-\boldsymbol\alpha_s(\boldsymbol\theta_0+\delta\boldsymbol\theta),
 \label{eq:app_lens_equation}
\end{align}
where $\boldsymbol\alpha_0$ and $\boldsymbol\alpha_s$ are the reduced deflections of the macromodel and the subhalo. Subtracting the two equations and retaining terms linear in the subhalo strength gives
\begin{equation}
 A_0\,\delta\boldsymbol\theta\simeq\boldsymbol\alpha_s,
 \qquad A_0=I-\nabla\boldsymbol\alpha_0,
 \label{eq:app_displacement}
\end{equation}
with all quantities evaluated at $\boldsymbol\theta_0$. The term $(\nabla\boldsymbol\alpha_s)\delta\boldsymbol\theta$ is second order, since both factors are first order. 

In the orthonormal eigenbasis $(\boldsymbol e_t,\boldsymbol e_r)$ of the nonsingular macromodel Jacobian $A_0$,
\begin{equation}
 A_0=\begin{pmatrix}\lambda_t&0\\0&\lambda_r\end{pmatrix},
 \qquad \lambda_{t,r}=1-\kappa_0\mp\gamma_0.
 \label{eq:app_eigenvalues}
\end{equation}
For a circular subhalo, let $\psi$ be the oriented angle from $\boldsymbol e_r$ to the deflection vector (from the subhalo toward the image), with $\boldsymbol e_r$ chosen $90^\circ$ counterclockwise from $\boldsymbol e_t$. Equation~\eqref{eq:app_displacement} then gives
\begin{equation}
 \delta\boldsymbol\theta\simeq
 -\frac{\alpha_s\sin\psi}{\lambda_t}\boldsymbol e_t
 +\frac{\alpha_s\cos\psi}{\lambda_r}\boldsymbol e_r,
 \label{eq:app_displacement_components}
\end{equation}
where $\alpha_s=|\boldsymbol\alpha_s|$. The displacement is thus enhanced along a near-critical eigenvector.

The subhalo changes the local Jacobian directly and by displacing the image. The macromodel eigenvalues shift by
\begin{equation}
 \delta\lambda_a=\nabla\lambda_a\cdot\delta\boldsymbol\theta,
 \qquad a=t,r,
 \label{eq:app_eigenvalue_shift}
\end{equation}
and its eigenvectors rotate by $\delta\phi_t\simeq\nabla\phi_t\cdot\delta\boldsymbol\theta$, where $\phi_t$ is the orientation of $\boldsymbol e_t$. In the original eigenbasis, the macromodel Jacobian is therefore
\begin{align}
 A_m(\boldsymbol\theta')&\simeq R\begin{pmatrix}
 \lambda_t+\delta\lambda_t&0\\0&\lambda_r+\delta\lambda_r
 \end{pmatrix}R^T\notag\\
 &\simeq\begin{pmatrix}
 \lambda_t+\delta\lambda_t&\delta A_{tr}^{(m)}\\
 \delta A_{tr}^{(m)}&\lambda_r+\delta\lambda_r
 \end{pmatrix},
 \label{eq:app_macro_matrix}
\end{align}
where, to first order,
\begin{align}
 R&\simeq\begin{pmatrix}1&-\delta\phi_t\\\delta\phi_t&1\end{pmatrix},\notag\\
 \delta A_{tr}^{(m)}&=(\lambda_t-\lambda_r)\delta\phi_t.
 \label{eq:app_macro_rotation}
\end{align}
In the same basis, the subhalo Hessian can be written as
\begin{equation}
 H_s=\begin{pmatrix}
 \kappa_s+\gamma_s\cos2\psi&\gamma_s\sin2\psi\\
 \gamma_s\sin2\psi&\kappa_s-\gamma_s\cos2\psi
 \end{pmatrix},
 \label{eq:app_subhalo_hessian}
\end{equation}
The total Jacobian is $A'\simeq A_m(\boldsymbol\theta')-H_s(\boldsymbol\theta_0)$. Defining $q_t\equiv\kappa_s+\gamma_s\cos2\psi$, $q_r\equiv\kappa_s-\gamma_s\cos2\psi$, and $h\equiv\gamma_s\sin2\psi+\delta A_{tr}^{(m)}$, we obtain
\begin{equation}
 A'\simeq\begin{pmatrix}
 \lambda_t+\delta\lambda_t-q_t&h\\
 h&\lambda_r+\delta\lambda_r-q_r
 \end{pmatrix}.
 \label{eq:app_full_matrix}
\end{equation}
The determinant then becomes
\begin{align}
 \det A'&\simeq (\lambda_t+\delta\lambda_t-q_t)\notag\\
 &\quad\times(\lambda_r+\delta\lambda_r-q_r)-h^2\notag\\
 &\simeq\lambda_t\lambda_r+\lambda_r(\delta\lambda_t-q_t)\notag\\
 &\quad+\lambda_t(\delta\lambda_r-q_r).
 \label{eq:app_det_expansion}
\end{align}
The terms $(\delta\lambda_t-q_t)(\delta\lambda_r-q_r)$ and $h^2$ are of second order; hence the off-diagonal element does not enter the first-order determinant. Since $\mu=1/\det A$, expanding the reciprocal of the determinant to first order gives
\begin{align}
    \epsilon
    &\equiv\frac{\mu'-\mu_0}{\mu_0}\notag\\
    &=\frac{\det A_0}{\det A'}-1\notag\\
    &\simeq-\frac{\det A'-\det A_0}{\det A_0}
    \notag\\
    &\simeq
    \frac{q_t-\delta\lambda_t}{\lambda_t}
    +\frac{q_r-\delta\lambda_r}{\lambda_r}.
    \label{eq:app_full_magnification}
\end{align}
The response separates into density, tidal, and image-drift terms, $\epsilon\simeq\epsilon_{\rm den}+\epsilon_{\rm tid}+\epsilon_{\rm drift}$, with
\begin{equation}
\begin{aligned}
 \epsilon_{\rm den}&=\kappa_s(\lambda_t^{-1}+\lambda_r^{-1}),\\
 \epsilon_{\rm tid}&=\gamma_s\cos2\psi(\lambda_t^{-1}-\lambda_r^{-1}),\\
 \epsilon_{\rm drift}&=\delta\boldsymbol\theta\cdot\nabla\ln|\mu_0|.
\end{aligned}
\label{eq:app}
\end{equation}
The density term is set by the local projected mass density, $\kappa_s=\Sigma_s/\Sigma_{\rm crit}$, which shifts both eigenvalues equally. The tidal term reflects the anisotropic shear, $\gamma_s$, and depends on the projected density contrast and orientation. The drift term describes the image sampling a different macromodel magnification, $\epsilon_{\rm drift}=\delta\boldsymbol\theta\cdot\nabla\ln|\mu_0|$.For a circular subhalo, the first two terms are even under reversal of the subhalo--image separation vector, while the drift term is odd.

Near a tangential critical curve, $|\lambda_t|\ll|\lambda_r|$. If the noncritical contribution is subdominant, substituting Eq.~\eqref{eq:app_displacement_components} yields
\begin{align}
 \epsilon\simeq{}&\frac{\kappa_s+\gamma_s\cos2\psi}{\lambda_t}
 +\frac{\alpha_s\sin\psi}{\lambda_t^2}\partial_t\lambda_t\notag\\
 &-\frac{\alpha_s\cos\psi}{\lambda_t\lambda_r}\partial_r\lambda_t,
 \label{eq:app_near_critical}
\end{align}
where $\partial_a\lambda_t=\boldsymbol e_a\cdot\nabla\lambda_t$. The first term is the direct perturbation; the other two describe image displacement, enhanced by $\lambda_t^{-2}$ along the near-critical direction. Higher-order terms become important when the perturbation is no longer small, particularly near a critical curve.

To test the first-order approximation, we compare the predicted magnification perturbations with those obtained by solving the full lens equation at fixed source position for J1042. Figure~\ref{fig:numerical versus linear} shows the fractional magnification changes of images A, B, and C in panels (a)--(c), and the corresponding signed cusp relation $R_{\rm cusp}^{\rm signed}$ in panel (d). The comparison probes the validity of the perturbative treatment in the regime relevant to the observed cusp anomaly.

\section{Subhalo contributions to the cusp anomaly and image positions}
\label{app:subhalo-roles}

In CDM realizations that reproduce J1042, a relatively low-mass subhalo near image A or B typically drives the cusp anomaly. The same subhalo often increases the astrometric residuals. More distant, massive subhalos can partly compensate for these shifts.

\begin{figure}[!tbp]
\centering
\includegraphics[width=\columnwidth]{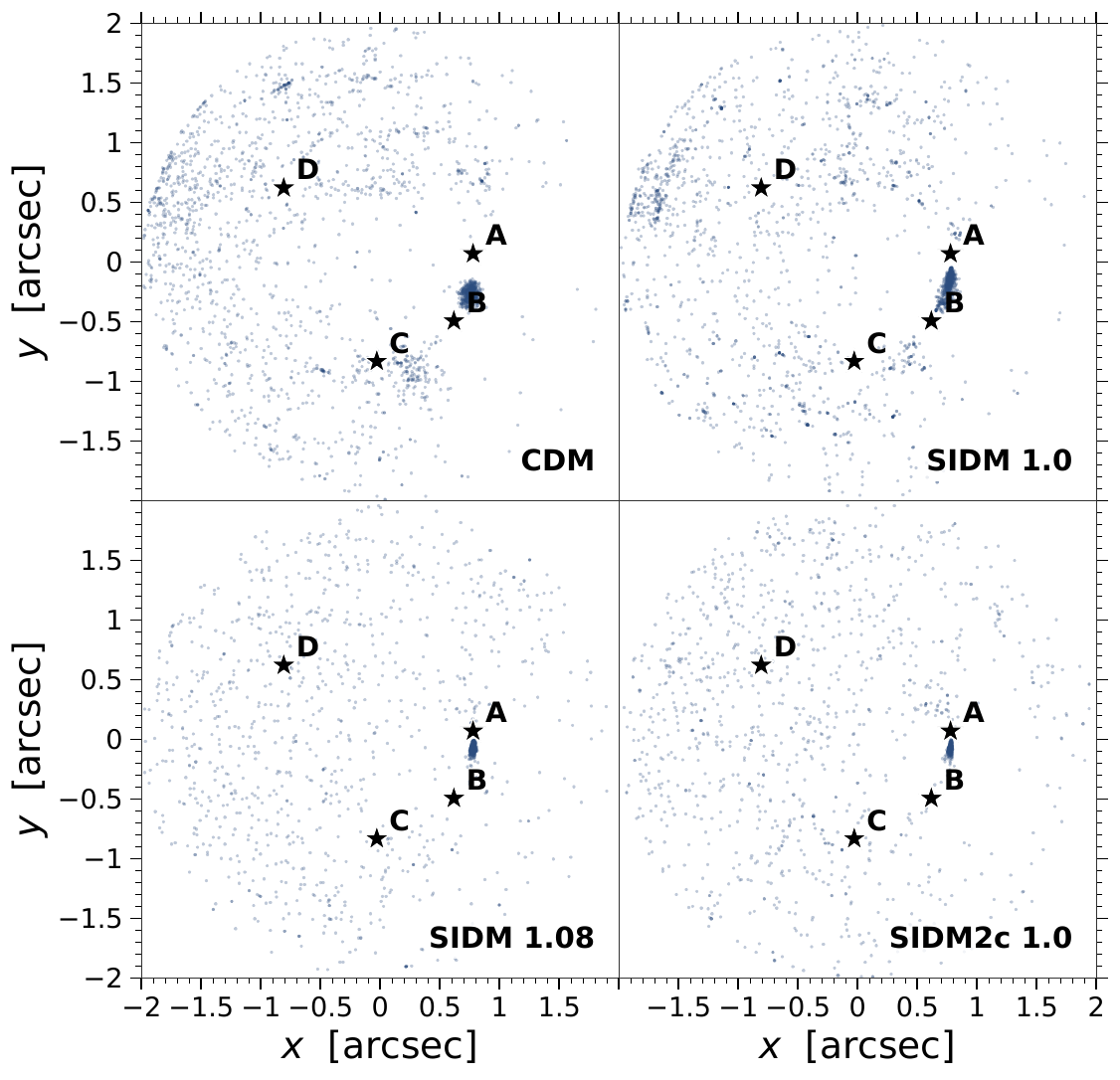}
\caption{Projected positions of active subhalos in the selected J1042 realizations. Stars mark the observed images. }
\label{fig:j1042-positions}
\end{figure}

Images A and B lie on opposite sides of the tangential critical curve. A small local change in convergence or shear can therefore alter their relative magnifications substantially. Figure~\ref{fig:j1042-positions} shows a concentration of subhalos near this pair in all four models. The fraction of active subhalos within $0.4''$ of A or B is $25.9\%$ in CDM and $30.7\%$ in SIDM at $\tau=1.0$. It rises to $56.1\%$ in SIDM at $\tau=1.08$ and $55.4\%$ in SIDM2c at $\tau=1.0$. In CDM, the median bound mass inside this region is about half that outside it ($6.53\times10^8$ versus $1.20\times10^9\,M_\odot$).

\begin{figure}[!tbp]
\centering
\includegraphics[width=\columnwidth]{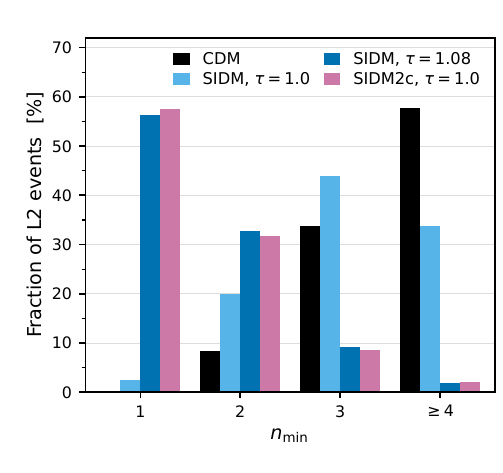}
\caption{Minimum number of subhalos, $n_{\rm lens}$, needed to reproduce the cusp ratio and image positions at fixed source position and macromodel.}
\label{fig:j1042-minimum}
\end{figure}

Figure~\ref{fig:j1042-minimum} shows that $91.7\%$ of CDM realizations require at least three subhalos, with a median $n_{\rm lens}$ of four. We find no single-subhalo solution in our CDM sample. In SIDM, one subhalo suffices in $2.4\%$ of realizations at $\tau=1.0$ and $56.2\%$ at $\tau=1.08$. The corresponding fraction in SIDM2c at $\tau=1.0$ is $57.5\%$. This trend is consistent with a compact subhalo producing a large local magnification change with a relatively small deflection.

In each CDM realization, we identify the \emph{decisive} subhalo as the one whose removal produces the largest absolute change in the signed cusp ratio. It lies within $0.4''$ of A or B in $89.1\%$ of cases and is the most massive in only $9.6\%$.

\begin{figure}[!tbp]
\centering
\includegraphics[width=\columnwidth]{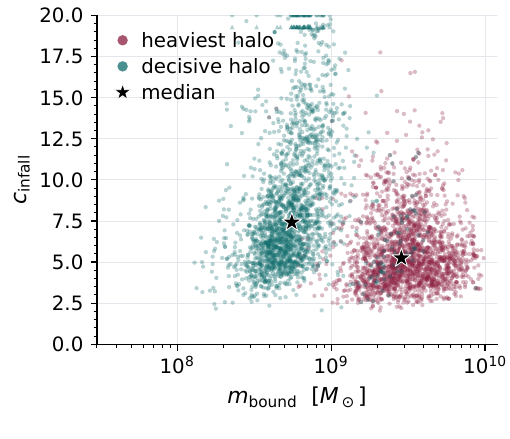}
\caption{Bound mass and infall concentration of the most massive (red) and decisive (teal) subhalos in the same CDM realizations. Stars mark the medians.}
\label{fig:j1042-roles}
\end{figure}

Figure~\ref{fig:j1042-roles} shows that decisive subhalos have a lower median bound mass ($5.55\times10^8$ versus $2.86\times10^9\,M_\odot$) and a higher median infall concentration ($7.4$ versus $5.2$). Their median distance to the nearer of A and B is $0.26''$, compared with $2.10''$ for the most massive subhalos.

We compare the two removals in CDM realizations for which we can identify all four images in both tests. Removing the decisive subhalo shifts the median $R_{\mathrm{cusp}}^{\mathrm{signed}}$ from $-0.408$ to $-0.179$, close to the smooth-model value of $-0.164$. The median $d_{\mathrm{rms}}$ falls from $0.047''$ to $0.035''$. In $84.1\%$ of cases, this removal both weakens the cusp anomaly and improves the astrometric fit.

Removing the most massive subhalo instead has a smaller effect on the $R^{\rm signed}_{\rm cusp}$ (median absolute change $0.066$ versus $0.231$) but raises the median $d_{\mathrm{rms}}$ to $0.097''$, with $97.1\%$ of cases exceeding the astrometric limit. In $86.3\%$ of the paired sample, removing the lighter decisive subhalo within $0.4''$ of A or B violates the cusp-ratio constraint, while separately removing the most massive subhalo more than $0.4''$ from both images violates the astrometric constraint.

Image positions respond to the net deflection, whereas magnifications also depend on its local gradients. A distant subhalo can thus reduce the positional offsets while largely preserving the magnification contrast between A and B.

\end{document}